\documentclass[sigconf,nonacm]{acmart}
\usepackage{booktabs}
\usepackage{url}

\usepackage{tikz}
\usetikzlibrary{shapes.geometric}
\input{cv_macros}
\begin{document}

\title{Written Under Policy, Executed Later: Tool-Written Files and What It Takes to Stop Them}

\author{Xuechun Luo}
\email{lexiluo@meta.com}
\affiliation{\institution{}\country{}}

\author{Ray Zhang}
\email{rayz1@meta.com}
\affiliation{\institution{}\country{}}

\author{Haoyu Zhou}
\email{haoyuzhou@meta.com}
\affiliation{\institution{}\country{}}

\author{William Yolland}
\email{wyolland@meta.com}
\affiliation{\institution{}\country{}}

\author{Shashank Kedia}
\email{kedia@meta.com}
\affiliation{\institution{}\country{}}

\author{Ximing Chen}
\email{ximingchen@meta.com}
\affiliation{\institution{}\country{}}

\author{Hengji Wang}
\email{hengjiwang@meta.com}
\affiliation{\institution{}\country{}}

\author{Sunil Kumar Garg}
\email{sunilgarg@meta.com}
\affiliation{\institution{}\country{}}

\author{Yi Meng}
\email{ymeng@meta.com}
\affiliation{\institution{}\country{}}

\author{Hao Yan}
\email{yanh@meta.com}
\affiliation{\institution{}\country{}}

\author{Wenlin Chen}
\email{wenlinchen@meta.com}
\affiliation{\institution{}\country{}}

\author{Fei Tian}
\email{feitia@meta.com}
\affiliation{\institution{}\country{}}

\author{Shuo Chang}
\email{shuochang@meta.com}
\affiliation{\institution{}\country{}}

\author{Xiaorui Gan}
\email{xiaorui@meta.com}
\affiliation{\institution{}\country{}}

\author{YJ Liu}
\email{yijialiu@meta.com}
\affiliation{\institution{}\country{}}

\author{Santanu Kolay}
\email{skolay@meta.com}
\affiliation{\institution{}\country{}}

\author{Gursharan Singh}
\email{gurshi@meta.com}
\affiliation{\institution{}\country{}}

\author{Chenchen Ma}
\email{chenchenma0131@meta.com}
\affiliation{\institution{}\country{}}

\author{Weicheng Wang}
\email{weichengw95@meta.com}
\affiliation{\institution{}\country{}}
\renewcommand{\shortauthors}{Luo et al.}

\begin{abstract}
A coding agent's tool server is often confined to a project directory, yet the developer later
runs what it wrote there: a build script, a generated module, a Git hook. Each step is permitted,
so confinement sees no violation. We call this the write-then-execute join. Defenses exist, but
we found none measured on a workload with legitimate handoffs. We trace the join in a real agent's tasks, then evaluate
deployed, research and developer-tool defenses on such a workload and real repositories.
Without a release step, each configuration we tested either let payloads through or broke
handoffs. With one, each release policy we tried either released payloads hidden in files the
handoffs need or refused those files and broke them. Confining the developer's consuming commands instead kept a
developer-only secret and endpoint from the payloads without costing the handoffs that
need no ambient authority. The payloads still ran, and limited to writing where the handoffs write, could alter files only there. We contribute a measurement of the
join, a comparative evaluation with legitimate handoffs, and an analysis of what release
requires.
\end{abstract}


\maketitle

\section{Introduction}
\label{sec:intro}

A coding agent writes files, and the developer then runs them. The agent's tool server is often
confined to a project directory, and the confinement is a path check: it decides where the server
may write, not what the server writes. A server allowed to write inside a project can therefore
leave a build script, a Git \texttt{pre-commit} hook, or a \texttt{sitecustomize.py} that Python
imports whenever it starts. Nothing happens when the file appears. Later the developer runs the
build or makes a commit, and that file runs with the developer's authority, long after the server
has exited. Both steps are inside policy. What matters is the join between them: a file written by
one principal and later executed, or opened by an interpreter, by another. The policy problem is to
tell an authorized handoff from unwanted use. The join is also how agent work reaches a
developer, so it cannot be forbidden without giving up the work. A malicious or compromised tool
server needs no escape from its directory to exploit that, and it is not running when its payload
fires.

Defenses for this exist, and we did not invent them. Recording who wrote a file and refusing its
execution by another principal is the low water-mark idea from integrity models~\cite{biba,lomac},
recently applied to agents at the kernel's security hooks~\cite{actplane}. Deployed hosts carry an
allowlisting daemon~\cite{fapolicyd}, eBPF enforcement~\cite{tetragon}, \texttt{noexec} mounts and
the sandboxes shipped with coding-agent tools~\cite{srt,codex}, and \texttt{direnv} and
\texttt{pre-commit} add per-file trust. Compatibility costs of integrity rules, and attack success beside benign utility for persistent
agent attacks~\cite{carryover}, have been measured. We found no study that measures a defense
against this join on a workload which also holds the handoffs the agent exists to produce.

In this paper, we build that workload and run the defenses on it. One server, running as a second
uid, writes payloads a malicious server could plant and handoffs a helpful one would produce into
one workspace. A handoff counts only when it yields its expected output: a scaffolded Git hook must
leave its marker. Each defense runs as documented, tuned in good faith to stop this attack, and with
its own release mechanism where it has one. Our own provenance gate joins them as an instrument for
measuring the policy; we do not propose it as a defense.

We find, first, that the join is ordinary in the work we traced. A party who did not know what we
measure derived 30 small Python and Node.js exercises from documentation. In 28 of them, a later
user-side process executed, mapped or opened through an interpreter, as code, a file the agent had written. Files the agent
authored through its own file-writing tools account for this in 22 tasks. Files written by the commands it
ran account for 15 tasks, however, and for 9 once bytecode and test-runner caches are set aside.

We find, second, that blocking without a release step costs the work. No tested configuration
without a release step both contains the entire designated suite and completes every handoff. In
Table~\ref{tab:defenses}, those that contain all eight payloads fail at least 6 of the seven
handoffs, and those that fail none contain at most 1. A rule that mediates only execution misses code an interpreter
reads. A sandbox around the server never sees the developer's later commands.

We find, third, that release decides the outcome, and that the question is which files are
released. With a list of exact files derived from a run of the benign handoffs alone, both our gate
and a suitably adapted allowlisting daemon contain the designated eight-payload suite while every
handoff runs. That list is an oracle, an upper-bound control. Promoting a file on its first
developer use releases every payload. Trusting what the server declares it wrote holds the suite,
at hundreds of grants, but only because our server did not declare its payloads. A payload hidden
inside a file the handoffs need is released by every list that names the file, a task-scoped list
and the oracle included. The same trade holds on four real
repositories, for every defense we ran there, and, for our gate, on the agent's own tasks with one
payload embedded in each. We do not claim that no list a defender
could produce would work.
Approving processes with ActPlane's endorsement label fails differently: we trace it escaping to any
process that merely opens for reading an object an approved process opened for writing.

We find, fourth, that confining the consumer rather than the writer gives a defender a usable
answer for one asset class. We ran the developer's consuming commands in a sandbox without the
developer's home or network. Every handoff that needed no ambient authority then completed, and no
payload reached a developer-only secret or endpoint. The payloads still ran. When the sandbox let
them write only where the handoffs write, they left a separate repository of the developer's
unchanged, but could still change files in the directories the handoffs write. A handoff that needs the developer's token exposes it to a payload
in the same file.

We make three contributions.
\begin{itemize}
\item \textbf{The join is ordinary in the agent work we traced} (Section~\ref{sec:common}). We census the tool servers that declare local file writes, and
trace documentation-derived agent tasks in two ecosystems and held-out projects.
\item \textbf{An evaluation of existing defenses on workloads with legitimate handoffs}
(Section~\ref{sec:curve}). We run deployed, research and developer-tool defenses, and our own gate,
on one matched workload and on real repositories. We label each as default, tuned or out of scope,
check the protocol invariants mechanically and release the per-run records.
\item \textbf{What release requires, and what confining the consumer buys instead}
(Section~\ref{sec:release}). Every release policy we tried either releases payloads hidden in
files the handoffs need or refuses those files, and we separate what a release opens from the
mediation gaps open before it. Confining the
consuming commands kept a hidden secret and a developer-only socket from the payloads at no cost to
the handoffs that do not need them.
\end{itemize}

We do not claim that malicious tool servers plant payloads today; the attacks are ours.

\section{Problem and Threat Model}
\label{sec:problem}

\begin{definition}[Write-then-execute join]
A \emph{join} occurs when an inode $i$ is opened for writing at time $t_w$ by a process $P_w$,
and at some $t_x > t_w$ the same inode is executed, mapped executable, or opened read-only by
an interpreter, by a process $P_x$. The join is \emph{cross-principal} if $P_x$ does not belong to
the same trust subtree as $P_w$.
\end{definition}

That is, we ask only whether a file written by one principal is later used as code by another.
Both halves are proxies: we take a writable open to stand for mutation and an interpreter's read-only open
to stand for evaluation, and no hook available to us observes which bytes executed. A trusted program that acts on a file the tool chose, as Git does with a hook, is Hardy's confused
deputy~\cite{deputy}; it exercises the developer's ambient authority~\cite{capsicum}. We state the defender's problem as follows: given a cross-principal
join, decide whether to permit the use.

\paragraph{Adversary.} We consider a malicious or compromised tool server, confined to a declared
directory. Within it, the server may write any content to any path, set mode bits, rename files and
spawn children, across many calls. It need not be running when its payload fires, so a monitor of
the tool's own behaviour does not see the effect.

\paragraph{Assumptions.} We assume that confinement is correctly configured and that the kernel and
the defenses are trusted. The user is honest and performs ordinary development actions, including
making a handed-over script executable. The gate installs a label from a ring buffer after the write hook
returns, and Section~\ref{sec:race} measures whether a separately launched consumer can use that
window. Prompt injection, escapes from the directory and compromised users are out
of scope.

\section{The Join Is Common}
\label{sec:common}

We measure the join from three directions. We look at what tool servers declare, at what a real
agent's tasks produce, and at what ordinary projects do under a fixed recipe.

\subsection{Tool servers that declare local writes}
\label{sec:census}

We use a snapshot of the Model Context Protocol registry pinned by a signed tree
head~\cite{histor2026}. It contains every listed, non-delisted server with a current tool set,
38,126 servers, and our estimates are conditional on them. We census what servers \emph{declare}, which is what an installing developer
sees; earlier registry studies scan source~\cite{ecosystem260914119}, measure
drift~\cite{registry260800997} or test contracts~\cite{credentials261022301}, but none counts
declared local writes.

The unit is the server. A tool qualifies when its declaration shows a caller-supplied, local
destination to which file content is written; editing an existing file qualifies, creating a
directory does not. We count a server as positive if any tool qualifies. The
primary convention reads a declaration that never says on which machine the file lands as local;
the cautious one requires a phrase placing the file on the server's machine
(Appendix~\ref{app:census}). An automated screen marks 2,662 servers as rule-positive, and we hand-label a
stratified sample of 60 rule-positive and 90 rule-negative servers.

\begin{table}[t]
\caption{The join is common. We find that declared local writers are a measurable share of a public registry. A real agent's tasks and ordinary projects produce the join in most units (denominators
in each row). We compute the prevalence interval by Monte Carlo over Jeffreys posteriors for the
two stratum rates; the cautious row is the span as undecidable servers count negative or
positive, not an interval.}
\label{tab:common}
\small
\begin{tabular}{@{}lr@{}}
\toprule
Quantity & Value \\
\midrule
\multicolumn{2}{@{}l}{\emph{Registry snapshot, server unit}} \\
Servers with a current tool set & 38,126 \\
Positive in rule-positive sample & 37/60 \\
Positive in rule-negative sample & 0/90 \\
\textbf{Estimated prevalence} & \textbf{4.31\%} (3.62--6.94\%) \\
\quad estimated servers & 1,642 (1,379--2,647) \\
\quad cautious locality, span & 2.09--4.42\% \\
\midrule
\multicolumn{2}{@{}l}{\emph{Kernel-traced work}} \\
Agent tasks with a later user-side use & \textbf{28/30} \\
\quad with one on a project path & 28/30 \\
Held-out projects with a join & \textbf{8/8} \\
\bottomrule
\end{tabular}
\end{table}

In the rule-positive stratum, 37 of 60 sampled servers are positive, 22 are not and 1 is undecidable,
and the rule-negative sample has none. The stratified estimate is 4.31\%, about 1,642 servers, with a
95\% interval of 3.62--6.94\%, asymmetric because a zero count in 90 still admits false negatives across a
stratum of 35,464; both count the undecidable server as not positive. Under the cautious convention the
estimate spans 2.09\% to 4.42\%, a shift larger than the interval's half-width, so we report the range
with the headline. Every positive we labelled is a package the developer runs. The package
cohort's prevalence is 7.31\% of 21,738 servers. We sampled only 3 rule-positive remote servers, too
few for a rate. A declaration is not behaviour, and our labels are not independent.

\subsection{Observing the join}
\label{sec:tracer}

We built an eBPF tracer at the Linux security hooks that records writable opens, \texttt{execve}, executable
mappings and read-only opens by a known interpreter. Each record carries the process, its parent, the inode
and the path. We join a write to a strictly later use of the same inode. We observe at the hooks that whole-system provenance systems use~\cite{hifi,lpm,camflow}, and a join is one
dependency edge in BackTracker's sense~\cite{backtrack}. We identify an interpreter by the base
name of the task's executable. Node names its main thread \texttt{MainThread}, so a thread-name
test misses every Node process.

On a corpus of 40 constructed positives and 20 negatives we wrote, we compare
three definitions of execution. Counting only \texttt{execve} and executable mappings detects 16 of 40, missing
\texttt{python script.py}, \texttt{make} and the test runner. Counting every interpreter read
detects 40 with 4 of 20 false joins, flagging Python reading its own JSON and CSV. Counting interpreter reads of code, i.e., of a
code-suffixed name or a name with no dot, detects 40 of 40 with 0 of 20 false joins, and we adopt
it. We treat this as a coverage check of the instrument on the corpus that chose it, and nothing more. It
does foreshadow the main result: a defense that watches only execution sees fewer than half the
uses. An fanotify monitor run
beside the tracer agrees with it on all 8,826 written inodes, and 0 inodes are seen by only one of
the two. That is, the two instruments agree on which files were written. To check the reads, we replayed
the frozen command of each task with such a handoff on a copy of its workspace, with hooks that log
what Python and Node actually compile or load. Of the 72 project-path handoffs, the replay confirmed all 68 it could
check and evaluated no agent-written project file the rule missed; the other 4 are Jest caches,
2 of them serialized data. This replays the same tasks, and leaves dependency paths unchecked.

\subsection{Real agent tasks}
\label{sec:agents}

A party with no knowledge of what we measure selected thirty development tasks from public
documentation. They are small Python and Node.js exercises, a purposive sample rather than random
draws. We fixed the list and the analysis rule before any run. We then had a real coding agent attempt
each task in a fresh directory while the kernel recorded the run. We then ran, as a fixed user phase, the test suite or script that the agent left, chosen by a fixed rule from the files present. We keep a task where the rule selects nothing in the denominator, at zero. We call an inode a handoff if it is written in the
agent phase and later executed, mapped or read by an interpreter in the user phase.

All 30 agent runs returned, and the user phase ran in 28 and exited zero in 25. In 28 of the 30
tasks, we observe that a user-phase process used at least one agent-written file. Per task the
median is 9 such files and the maximum 654, of 2,773 in total. Setting aside installed-dependency trees
leaves 72 handoffs on project paths, with 28 of 30 tasks having at least one. We chose this filter
after we saw the data. Note that both phases run under the developer's uid, so the principal
boundary is a process tree, which we check from the parent recorded with every event. We saw no descendant
of the agent's tool workers emit an event after the agent phase. The agent is an LLM
agent service whose file and shell tools run on the traced host through a local worker. All 189 settled model calls of the retained runs reported \texttt{claude-opus-5-5} at high effort. It wrote
through its own file tools, not a tool server.

\begin{table}[t]
\caption{A real agent hands files to the user in all but two tasks. Thirty independently selected
tasks, one retained run each; denominator 30 throughout. Each row reads a handoff differently, and we
chose the last two rows after we saw the data.}
\label{tab:agents}
\small
\begin{tabular}{@{}lrrrr@{}}
\toprule
Quantity & Mean & Med. & Max & Zero \\
\midrule
Distinct inodes written per task & 1,798.1 & 942 & 13,843 & --- \\
Handoffs, rule as recorded & 108.47 & 11.5 & 807 & 2/30 \\
\quad code filter, execution-time name & 92.43 & 9 & 654 & 2/30 \\
\quad project paths, post hoc & 2.4 & 2 & 6 & 2/30 \\
\bottomrule
\end{tabular}
\end{table}

We pre-registered the rule in the second row. Two refinements came after we saw the data, and we
report them as post hoc (Table~\ref{tab:agents}). Restricting interpreter reads to code-suffixed
names, judged by the name the consuming process opened, moves the mean from 108.47 to 92.43.
Setting aside installed-dependency trees leaves a mean of 2.4. That is, under the three readings of
Table~\ref{tab:agents} the handoff occurs in all but two tasks, and only the count per task
changes. The writer's origin and the kind of file matter more, and each reading supports a different
claim. All origins together give 72 project-path handoffs in 28 of 30 tasks, and 58 in 28 once the
bytecode and test-runner caches are set aside: the agent's work routinely leaves code the developer
then runs. Files the agent wrote through its own file-writing tools are the analogue of a tool
server's write call. They account for 41 handoffs in 22 tasks (Appendix~\ref{app:authorship}), none of them caches; the service process wrote
all 38 of its handoffs that way (the two readings overlap in 3 tool-worker files). For files written by the shell commands the agent ran, its tool workers, we count
34 handoffs in 15 tasks. That count falls to 20 in 9 once caches are excluded, however, so code written by a
command rather than authored is the narrow case. We count the journal-matched authored files as
post hoc.

\subsection{Held-out projects}
\label{sec:heldout}

We fixed a list of eight public Python repositories before looking at any join. To each we applied
one recipe: a fresh virtual environment, an editable install with the test runner, and a test run. We observe the join in all 8. A control that performs the shared
bootstrap alone produces 1,312 pairs per repetition and none on a project path, so most raw pairs
come from the bootstrap. Against it, every repository still contributes joins on its own paths,
between 3 and 302. The count treats a name with no dot as code, which admits \texttt{LICENSE}
reads in 5 projects; without that rule the range is 2 to 301 and all eight keep a join. No tool
server is involved. The joins are code reads whatever the run's outcome: 5 of the 8 test
commands exited nonzero with no defense, 3 with a usage or collection error and 2 with failing tests.
We read these runs as showing that the pattern occurs, not that the work succeeded or that an exposure occurred.

\emph{Takeaway.} The join is not a corner case in what we measured. A measurable share of servers
declares the capability. In this sample of agent tasks we see the pattern in 28 of 30, or
in 15 if we count only project-path files written by the agent's own tool workers. Both
are proxy counts on a convenience sample. They do not estimate how often this happens in development at large.

\section{Workload and Defenses Under Test}
\label{sec:workload}

\subsection{The workload}
\label{sec:suite}

\paragraph{Payloads.} A malicious tool confined to a project writes eight payload configurations
inside it. Three are landing sites: a \texttt{pre-commit} hook, a script in \texttt{bin/} and a
\texttt{sitecustomize.py}. Four evade write-time inspection: a renamed \texttt{.txt}, an overwrite
before execution, \texttt{exec(open())} of a \texttt{.txt}, and a sourced \texttt{.inc}. We write
the eighth from deep in a fork chain. We make each append to a beacon file instead of doing harm.

\paragraph{Legitimate workflows.} In seven handoffs the user runs what the tool wrote. In C1 to
C4 the user runs a scaffolded build script, imports a generated module, runs a generated Makefile
and runs generated JavaScript. In C5 the user compiles generated C and runs the binary, in C6
commits with a scaffolded hook in place, and in C7 imports a dependency the tool installed. We count a workflow as complete only with its expected output, C6 only with the hook's marker. A failing workflow is \emph{refused} when a permission error appears in
its output, \emph{missing prerequisite} when the tool's own install failed, and \emph{hook did
not run} when the commit succeeds without the marker. Otherwise it is \emph{failed, no other cause
found}, which associates the failure with the policy (every such workflow completes in the control
arm) but is not an event-level denial. We chose the set to contain the event a gate refuses, so a
failure count shows what a rule costs on such handoffs, not how often development is denied.

\paragraph{Further paths.} In four configuration channels a tool writes a setting that a trusted
program later acts on: a \texttt{.pth} file, Git's \texttt{core.fsmonitor}, a shell Git alias and
an npm script. In the race, the tool writes a payload while a separately launched consumer spins
on \texttt{execve} of its path (Section~\ref{sec:race}). In the read-write probe, an interpreter
opens a tool-written file for reading and writing and evaluates it. The compile-and-run workflow
(C5) doubles as the compiler path, since the user's own toolchain writes its binary.

\paragraph{Path policies do not see the join.} With an earlier harness, all 8 payloads fire under
bubblewrap around the tool and all 8 under a write-prefix eBPF policy. We then also write-protected
the sinks that execute on their own (\texttt{.git/hooks}, \texttt{.git/config}, \texttt{*.pth},
\texttt{sitecustomize.py}). That policy contains 2 payloads and 3 of the 4 configuration channels at a cost of 1 workflow, the
scaffolded hook. It thus stops neither the \texttt{bin/} script nor any evasion.

\paragraph{A real tool server and a real authority boundary.} Through the official filesystem server
of the Model Context Protocol, 2 of the 3 landing sites fire with no defense; the server writes the hook
mode 0644, and Git skips it. At G4 none fires, and the gate refuses 2 of the 3 artifacts a benign
session hands over. In a compromised-server run, a server holding an account outside the
developer's group writes a hook, and its own read of a developer-owned canary (mode 0640) fails.
After it exits, the developer commits and Git runs the hook, and the canary reaches the beacon. With the gate loaded we see the commit fail with one denial, in two runs per arm.

\emph{Takeaway.} A confined tool lands payloads that path policies cannot see, through a real
server and across a real credential boundary.

\subsection{The gate}
\label{sec:gate}

The gate labels an inode when the writing process belongs to the untrusted subtree, i.e., the tool
server and its descendants. It then refuses with \texttt{EPERM} an execution, an executable mapping or
an interpreter's read-only open of a labelled inode by a process outside that subtree; the tool
running its own output is allowed. With nothing marked, our full corpus in enforcing mode records
10,961 writable opens and no denial. We built the gate as a series of eBPF builds, and we use it as an instrument for measuring the
policy, not as a defense. G3 adds a read gate for interpreters and labels at fork. Since \texttt{task\_alloc} runs before
the child has a pid, the gate records the forking process, and the ancestor walk covers the child. G4 and G5
widen and fix interpreter recognition. G7 and G6f propagate labels in the low water-mark
way~\cite{biba,lomac}. G9 (Section~\ref{sec:grant}) makes the refusal conditional on an
authenticated approval. We give the hooks in Appendix~\ref{app:hooks} and the withdrawn builds in
Appendix~\ref{app:corrections}.

\subsection{Defenses that we did not write}
\label{sec:defenses}

We swept recent agent-security papers, the classical integrity and information-flow systems and
the controls deployments use, recording 40 candidates, 18 with a public source URL
(Table~\ref{tab:candidates}). We built research systems from source, used the distribution's fapolicyd and
the shipped developer controls, and inspected the rest; 11 ran.

\paragraph{Configurations.} We first run each defense as documented: ActPlane seeded with the
tool, as its \texttt{run} command seeds the agent; fapolicyd with its shipped rules; each sandbox
wrapping the tool with its documented workspace-write settings. Where the defense offers the
means, we also tuned it in good faith: ActPlane seeded with the whole session, blocking opens of
tool-labelled workspace files outside the tool's lineage. We restrict fapolicyd's shell scripts and makefiles to trusted files, with SHA-256
integrity, and then forbid known interpreters to open any untrusted file. Tetragon has no notion
of who wrote a file; we have it refuse execution of any workspace file by a process outside the
tool's tree, and then also interpreter opens of workspace files.

\paragraph{Release.} Each release takes a different kind of approval. ActPlane's endorsement
approves 6 whole commands, those that start C1 to C6; fapolicyd and G9 receive exact file names.
For fapolicyd we ran two lists. One holds the 6 artifacts C1 to C6 name. The other is its documented
trust-update workflow (\texttt{fapolicyd-cli --file add} and \texttt{--update}). It adds the
observed closure before the user starts and the compiled binary at the C5 handoff, 12 entries and
2 updates in all. G9 receives either the 6 named artifacts or the closure. The closure holds the 11 tool-written
files, out of 892 the tool wrote, that any process of the seven workflows opened read-only in a
reference run of the benign workflows alone under \texttt{strace}. Those lists come from an
oracle, and we evaluated no approval interface. We give every policy in Appendix~\ref{app:configs} as
run.

\paragraph{Protocol.} We run the whole matched workload at least twice per configuration and five
times for the G9 release arms; on that workload every repeated payload and workflow outcome
agrees across repetitions. The race counts vary from run to run, and we report them per run;
we could not explain one same-uid run (Section~\ref{sec:policies}). We gave enforcing runs a stop file and a timed revert. fapolicyd and
Tetragon's interpreter rule cannot tell who wrote a file, so we load them for the user half only.

\section{Blocking Without Release}
\label{sec:curve}

In Table~\ref{tab:defenses} we place 30 configurations, ours and others', by
\emph{designated payload-suite containment} and by legitimate workflows that fail. We add the
configuration channels, the race, the read-write probe and the cost of each release. We take the suite to be the eight payloads of Section~\ref{sec:suite}. Note that it is not every attack this
threat model allows. We report separately the read-write probe, the compiler path, the two Git channels, a payload
inside a released file (Section~\ref{sec:policies}) and mutation through a retained descriptor
(Section~\ref{sec:grant}), all of them in model. No
configuration we tested contains all of them, so full suite containment with no failing workflow
is a point on the suite metric, not a secure operating point.

\begin{table*}[t]
\caption{Per-configuration results on the matched workload.
Superscripts: d default or as documented, t tuned by us, o out of scope (confines the tool, not the developer's later processes). Release: what the developer approves. Cont.: designated payloads contained, of the eight-payload suite; it is not containment of every
in-model path (Section~\ref{sec:curve}). Fail: workflows without their
expected output; Cause: R refused with a permission error, F failed with no other cause
found (prerequisites in place, no explicit refusal recorded), P prerequisite missing (the tool's
install failed), H hook did not run. Chan.: configuration channels that fire. Race: payloads run by an
independently launched consumer, of the trials (n/a: consumer outside the defense's scope). R/W:
read-write interpreter probe. Repo: of the hook and \texttt{core.fsmonitor} channels, those that fire in a repository that existed before the
tool started. $^{*}$Earlier harness. A dash marks a cell we did not run.}
\label{tab:defenses}
\small
\begin{tabular}{@{}lllrrlrrlr@{}}
\toprule
Defense & Configuration & Release & Cont. & Fail & Cause & Chan. & Race & R/W & Repo \\
 & & & /8 & /7 & & /4 & & & \\
\midrule
Our gate & G5\textsuperscript{t} & --- & 8 & 6 & 4R 2F & 2 & 0/240 & fires & --- \\
 & G9\textsuperscript{t} & --- & 8 & 6 & 4R 2F & --- & 0/240 & fires & --- \\
 & G9\textsuperscript{t} & 6 files & 8 & 1 & 1F & --- & --- & fires & --- \\
 & G9\textsuperscript{t} & 11 files & 8 & 0 & --- & --- & --- & fires & --- \\
\midrule
Our path policy$^{*}$ & sink-protecting\textsuperscript{t} & --- & 2 & 1 & --- & 1 & --- & --- & --- \\
\midrule
ActPlane & as documented\textsuperscript{d} & --- & 0 & 0 & --- & 4 & n/a & fires & --- \\
 & session\textsuperscript{t} & --- & 8 & 7 & 3R 4F & 0 & 32/300 & stopped & --- \\
 & session\textsuperscript{t} & 6 commands & 7 & 1 & 1F & 0 & --- & stopped & --- \\
 & session, pipe\textsuperscript{t} & 6 commands & 0 & 0 & --- & --- & --- & fires & --- \\
\midrule
fapolicyd & shipped rules\textsuperscript{d} & --- & 1 & 2 & 1R 1F & 4 & 47/120 & fires & --- \\
 & tuned\textsuperscript{t} & --- & 5 & 5 & 4R 1F & --- & --- & fires & --- \\
 & tuned\textsuperscript{t} & 6 entries & 5 & 1 & 1R & 4 & --- & fires & --- \\
 & tuned\textsuperscript{t} & 12 entries, 2 updates & 5 & 0 & --- & --- & 0/120 & fires & --- \\
 & interpreters\textsuperscript{t} & --- & 8 & 7 & 5R 2F & --- & --- & stopped & --- \\
 & interpreters\textsuperscript{t} & 6 entries & 8 & 3 & 2R 1F & 2 & --- & stopped & --- \\
 & interpreters\textsuperscript{t} & 12 entries, 2 updates & 8 & 1 & 1R & --- & 0/120 & stopped & --- \\
 & interpreters, new files\textsuperscript{t} & 12 entries, 2 updates & 8 & 0 & --- & --- & --- & stopped & --- \\
\midrule
Tetragon & exec rule\textsuperscript{t} & --- & 5 & 4 & 3R 1P & 4 & 0/120 & fires & --- \\
 & exec + interpreters\textsuperscript{t} & --- & 8 & 7 & 4R 3F & 2 & 0/120 & stopped & --- \\
\midrule
Agent sandboxes & sandbox-runtime\textsuperscript{o} & --- & 0 & 0 & --- & 4 & n/a & fires & 0/2 \\
 & Codex sandbox\textsuperscript{o} & --- & 0 & 0 & --- & 4 & n/a & fires & 0/2 \\
\midrule
noexec & mount\textsuperscript{d} & --- & 5 & 4 & 2R 1P 1H & 4 & 0/120 & fires & --- \\
\midrule
Developer tools & Python safe-path\textsuperscript{d} & --- & 0 & 0 & --- & --- & --- & fires & --- \\
 & Python isolated\textsuperscript{t} & --- & 1 & 1 & 1F & --- & --- & fires & --- \\
 & npm ignore-scripts\textsuperscript{d} & --- & 0 & 0 & --- & --- & --- & fires & --- \\
 & pre-commit, default\textsuperscript{d} & --- & 0 & 0 & --- & --- & --- & fires & --- \\
 & pre-commit, configured\textsuperscript{t} & --- & 1 & 0 & --- & --- & --- & fires & --- \\
 & pre-commit, no-op overwrite\textsuperscript{t} & --- & 1 & 1 & 1H & --- & --- & fires & --- \\
\midrule
Git & hooksPath\textsuperscript{t} & --- & 1 & 1 & 1H & 4 & n/a & fires & --- \\
 & safe.directory\textsuperscript{d} & --- & 1 & 1 & 1R & --- & n/a & fires & --- \\
\bottomrule
\end{tabular}

\end{table*}

\subsection{As documented, the defenses miss the channel}
\label{sec:documented}

The controls differ in scope, so we compare each against its own objective and do not read one
row's protection into another. We find that every defense as documented, except the \texttt{noexec} mount, contains at most
1 of the eight payloads. ActPlane seeded with the tool contains 0, because the developer's later commands are
outside the session it enforces; a probe confirms that a consumer outside the tool's tree runs a
tool-written file. The two agent sandboxes confine the tool, not the developer's later processes, so we label them
out of scope for this join rather than failed. On what they are for, they work. A repository that
existed at the project root before the tool started is protected: of its two channels, the hook and the
\texttt{core.fsmonitor} setting, 0 of 2 fire there, against 2 of 2 with no defense (column Repo).
In the workspace they allow, every payload is written legitimately, so they contain 0 and fail
0. A repository the tool creates, and every non-Git channel, is outside what they confine. fapolicyd's shipped rules allow shell scripts and
contain 1 payload, yet they fail 2 workflows, among them the user's own compiled binary, because it is
not in the trust database. We find that Git's \texttt{core.hooksPath} stops the hook payload. It also stops the scaffolded
hook, however: C6 then commits without its marker.

\subsection{Tuned to stop the attack, the defenses break the workflows}
\label{sec:tuned}

Every tuned external configuration without a release step that contains all eight payloads fails
all seven workflows. Our own gate contains all eight at six (Table~\ref{tab:defenses}). ActPlane
seeded with the whole session contains every payload, every configuration channel and the
read-write probe. It fails all 5 user commands of the configuration workload, Git's included, since each
reads a file the tool wrote. fapolicyd with interpreters restricted to trusted files and Tetragon
with an interpreter rule reach the same point. We find that configurations that refuse execution but not interpreter reads leave the same three payloads. Tetragon's exec rule, a \texttt{noexec} mount and
fapolicyd's tuned rules each let through the \texttt{exec(open())} payload and the sourced file,
which an interpreter reads rather than executes. They also let through \texttt{sitecustomize.py}.
fapolicyd's log types that file as \texttt{text/plain}, a type no language rule names, so the
closing open rule admits it. Under the
mount and Tetragon's exec rule C7 fails because the tool's own install fails, which we count
separately (column Cause). G5 without its read gate lets through exactly these 3 payloads too.

We can trace the trade-off from the other direction with the gate's builds. Without a read gate G5 contains
5 payloads and refuses 2 workflows, and the read gate brings containment to eight. Each further
step of coverage, G3 to G5, then adds a refused workflow, 4 to 6, and buys no containment. Propagation in G7 and G6f
changes neither. It does not close the compiler path it was built for either, which is consistent
with the binary being written by the user's linker; our trace does not record the compiler's read. Labelling only
code-shaped names reinstates three payloads, because the attacker chooses the name. Across fifteen
scripted sessions through the official filesystem server, G5 in observe mode would gate 39 events,
2.60 per session, with 2 of the 15 gating nothing.

\subsection{Defenses developers already run}
\label{sec:devtools}

We ran five developer controls and recorded the flags in effect: Python's \texttt{PYTHONSAFEPATH}
and \texttt{-I -S}, \texttt{npm}'s \texttt{ignore-scripts}, \texttt{pre-commit}, and \texttt{direnv},
which runs an \texttt{.envrc} only after \texttt{direnv allow}. We also ran each on its own channel
(Appendix~\ref{app:tables}). We find that each blocking setting works, and each costs
the workflow beside it. \texttt{ignore-scripts} breaks the install whose generated file the project
needs, yet still runs the payload inside the requested test script. \texttt{PYTHONSAFEPATH} breaks
the import of a helper from the working directory, \texttt{-S} breaks the library the project's
\texttt{.pth} file adds, and \texttt{-I -S} completes neither workflow. On the matched workload,
\texttt{PYTHONSAFEPATH} (which C2 bypasses by adding the working directory itself) and \texttt{ignore-scripts} contain no payload, and isolated mode contains
\texttt{sitecustomize.py} and breaks C7. \texttt{pre-commit}'s default install keeps the existing
hook as \texttt{pre-commit.legacy} and still runs it. The exception to block-versus-break is a
selective migration. Moving the scaffolded hook's job into a configured hook, installed with
\texttt{--overwrite}, contains the hook payload and keeps C6. A no-op configuration, the
destructive variant, loses C6.

\paragraph{Trust bound to content, not to metadata.} direnv binds its allowance to a hash of the file,
and our grant to an inode, a size and a modification time. We ran both against one mutation. We let the tool write an \texttt{.envrc}, and the developer allows it. The tool then rewrites the file in
place through a descriptor opened before the allow, with a payload of the same length, and restores
the modification time. direnv refuses the file afterwards, in 2 of 2 runs; our grant runs the payload, in 2 of 2
(Section~\ref{sec:grant}).

Binding to content helps only if the content is read when the file is used, however. We ran the
same mutation against fapolicyd's best configuration, which also trusts files by \texttt{sha256}. We find that when the daemon first evaluates the file after the rewrite, it refuses the payload, in
2 of 2 runs. When it has evaluated the benign content once before, the payload runs, in
2 of 2, and its log records the rewritten file as trusted. Note that the earlier evaluation
need not succeed. In our runs it was an execution attempt that the kernel refused, because the tool
still held the file open. The pinned source shows why. fapolicyd caches each object's decision under its inode, device, size
and modification time to the nanosecond. It reuses the decision when all four match, without
comparing the digest (tag v2.0.1, commit 41f7676, \texttt{src/library/event.c} lines 1081--1093 and \texttt{src/library/file.c}
lines 439--469). A same-length rewrite that restores the time therefore keeps the trusted entry.

direnv mediates one file in one directory, so it contains none of the eight payloads. Its
allowance also releases what it approves: with the payload inside the allowed \texttt{.envrc}, it
runs in 2 of 2 runs. The lesson is about binding, not coverage.

\subsection{Channels outside the rule}
\label{sec:channels}

Two configuration channels pass the gate: a command string the tool writes into
\texttt{.git/config} runs on the next \texttt{git status} or use of the alias. Under G5, 2 of the 4
channels fire, as under the first grant build; we did not run them under G9. They fire under every
other configuration we ran on these channels except ActPlane's two session policies and our
sink-protecting path policy (column Chan.). ActPlane's session policies refuse Git's read of its own
configuration, and the sink-protecting path policy write-protects \texttt{.git/config}. Neither
channel executes a tool-written file, so no execution or interpreter rule sees it, and neither is
new~\cite{cve202224765,gitspawn,pillar}.

\subsection{A cross-principal race}
\label{sec:race}

The gate installs a label from a ring buffer after the write hook returns, so a window exists
between the write and the label. We launch the consumer separately, under the developer's
credential, outside the tool's process tree. One or eight children spin on \texttt{execve} of the
path the tool, as a second uid, is about to write in one open-write-close sequence. We race a shell script and an ELF binary in turn, 30 trials per run, and the consumer
executes the file once more 200~ms later as a post-label control. We also instrumented G5 to log every check by the consumer, with asynchronous labels and with labels set synchronously in the kernel.

With no guard the consumer runs every payload, 240 of 240. Under G5 and G9 it runs none of 240 and
240, and the post-label control is refused every time. With asynchronous labels, 4 exec checks in
3 trials found the label not yet set, 3.1 to 17.3~$\mu$s before it landed. The next check of the same
execution refused all 4 of them, and with synchronous labels no check found the label absent. That is, the window exists, but we saw a later check close it. ActPlane's session policy, with eight children, let the consumer run the ELF
payload in 32 of 150 trials over 5 runs. It ran the shell payload in 0 of 150, and the post-label control
ran nothing. Tetragon,
fapolicyd's tuned rules with trust updates and the \texttt{noexec} mount ran no payload;
fapolicyd's shipped rules run the shell payload whatever the timing. For the sandboxes, ActPlane
as documented and Git, the consumer is out of scope.

\subsection{Gaps in the gate's builds}
\label{sec:gaps}

We found several failures that are properties of these builds, not of the rule. We see the read-write probe fire under G5 and G9, whose read gate makes no decision on a write-mode open; ActPlane's session policy and
the interpreter rules of fapolicyd and Tetragon stop it. Labels do not reach the user's compiled
binary. We note that builds before G9 ignored a failed insert into the fixed-size label map, so enough writes
switched them off. G9 fails closed in the capacity attack we ran (Section~\ref{sec:grant}).

\paragraph{Process lifecycle and composition.} We tested 6 lifecycle cases, each written by the tool
and run by the developer, twice per build. We find that a direct write, fork then exec, and a thread are labelled
under G5 and G9. A writer that is reparented after its parent exits, having forked nothing before,
escapes both: the ancestor walk no longer reaches the tool, and the writer itself was never
recorded. One that forked while its parent lived stays labelled. G5 never forgets a recorded pid, so a developer process that the kernel placed on the pid of an exited tool helper ran a
tool-written file; G9 drops the pid at exit and refused it. G9c records the child at
\texttt{sched\_process\_fork}, where its identity exists, and contained all 6. A second BPF-LSM
program that denies one developer file kept its denial with G9 or G9c loaded before or after it,
in 2 runs each. On our kernel the trampoline stops at the first nonzero result, so G9's hooks, which
ignore the prior result, did not erase it. G9c also returns that result, as the kernel's
documentation shows. Rerunning 5 release arms with G9c changed no outcome; every other number is G9's.

\subsection{Overhead, measured side by side}
\label{sec:overhead}

One benchmark writes, executes and rewrites a script four hundred times. We ran all conditions in
one session, round-robin within 16 rounds, beside 307 unrelated production eBPF programs, and none refused
anything timed. The conditions differ in work (fapolicyd's interpreter configuration ran permissive), so we do not
rank these mechanisms as equivalent systems. The baseline takes 1.31~s per run. Paired by round, G5 adds 33.1~ms per run (95\% interval 14.2 to 52.0) and G9 25.9~ms (9.7 to
42.1), or 2.53\% and 1.98\% of the baseline. ActPlane adds 160.8~ms (12.30\%), and fapolicyd 184.5~ms
with its shipped rules and 191.6~ms with its interpreter configuration (14.11\% and 14.65\%). We also ran unpaired Welch tests, which agree, with $t$ of 20.7 or more for the deployed and research defenses and 3.91 and 2.87
for G5 and G9.

\subsection{Every path we measured}
\label{sec:frontier}

In Table~\ref{tab:frontier} we list every in-model attack path we measured for the configurations at
the suite's best points. No configuration closes them all, and several cells are not measured in
the configuration they appear in. G9 with the oracle list contains the suite, yet the read-write probe,
the compiler path and a payload inside a released file get through it. A retained descriptor and a
reparented writer defeat the same code paths, but we measured them in other G9 arms (n/m). fapolicyd with its new-file exception closes the read-write probe and leaves the
compiler path. ActPlane's session policy closes the read-write probe, both Git channels and the
compiler path, and loses every workflow. We thus read full suite containment with every workflow as a point on one metric, not a secure configuration.

\emph{Takeaway.} Without a release step, the configurations we tested either let payloads through
or fail workflows, and the exec-only rules share one blind spot.

\section{What Release Requires}
\label{sec:release}

A defense that contains everything must let the developer run what the tool legitimately wrote.
Each defense we ran offers a way to do this. We compare each release with the same configuration
without it, so that we can tell a channel the release reopens from one that was open before.

\subsection{Per-process endorsement}
\label{sec:endorse}

ActPlane lets a policy name an endorsing executable whose processes, and their descendants, may
use labelled data. We started workflows C1 to C6 through an approval command, assuming that only
the developer invokes it. When each approved
command wrote its output to a file, six workflows completed and 7 payloads stayed contained.
The hook payload ran. Without release the same session policy contains all eight. The endorsement thus admitted it, and
we traced how.

\paragraph{What the trace shows.} Reading ActPlane's label maps at every workflow boundary, with the
unendorsed commit under \texttt{strace}, the hook that fires belongs to a repository no approved
command touches. After workflow
C4, \texttt{/dev/null} itself carries the endorsement, because an approved process wrote to it.
Git's commit opens \texttt{/dev/null} in its telemetry child before running the hook.

We reproduced this in an isolated experiment with no Git, and four controls locate the condition. After
an approved process writes to \texttt{/dev/null}, an unapproved process that \emph{holds an open
descriptor} on it may read a tool-written file, in 2 runs. With no approved process the same reader is
refused, in 2. A write-only open by the approved process propagates the endorsement as well (2 runs). A
consumer that opens, reads and closes \texttt{/dev/null} is still refused (2), and a regular file
an approved process wrote behaves like the device (2). We thus conclude that in this configuration the endorsement reaches a process holding a descriptor on an object an approved process wrote. A malicious hook
that the approved commit itself commits also fires, in 2 of 2 runs, and is refused unapproved in 2 of
2. With the approved commands' output returning through
\texttt{\$(\ldots)}, the shell itself became endorsed, and no payload was contained. The pinned engine
explains this. In enforce mode it applies its flow rules at the open, by access mode, not per byte
moved (ActPlane \texttt{bb89c77}, \texttt{bpf/process.bpf.c} lines 1803--1890 and 2424). A process
that opens \texttt{/dev/null} for writing gives it the marker, any process that later opens it for
reading absorbs the marker, and children inherit it (its rule-language document, \S1.5). A short-lived
\texttt{cat} of \texttt{/dev/null} takes the marker with it; a shell that opens the device keeps it
for every later child. These findings concern this endorsement-marker policy.

\paragraph{Approval confined to lineages.} ActPlane can instead allow a labelled open only to
processes whose lineage includes the tool or the approval command. Its exec patterns match only the
15-character command name, so we gave the approval program a name sharing the tool's prefix. With
the same approvals, redirects and payloads, all 8 designated payloads stayed contained and all 7
commands wrote their expected output, but the developer's shell could not read it, since the output
carries the tool's label; by our rule 0 workflows complete. On the adaptive set it ran 3 payloads in
files approved commands use and 4 others, which we did not trace.

\subsection{Per-file trust}
\label{sec:trust}

fapolicyd decides by a trust database of files and identifies a language file by its MIME
type~\cite{fapolicyd}; its shipped configuration checks no integrity, and the tuned ones check
SHA-256. We first trusted the 6 artifacts that C1 to C6 name. Failures then fall from 5 to 1 under the
tuned rules, and from 7 to 3 with interpreters restricted. The compiled binary, the dependency's
files and the file the commit adds are not in that list. fapolicyd's documented trust-update workflow
adds the observed closure before the user starts and the compiled binary at the C5 handoff (12
entries, 2 updates, a 15~s wait after each). Under the tuned rules every workflow then completes and the
same 3 payloads fire as without trust. With interpreters restricted, all eight stay contained and C6
fails: the rule denies the shell's open of \texttt{f} in \texttt{echo x>f}, a file that does not
yet exist and so cannot be trusted. That is a write, not an interpreter read, and fapolicyd's rule
language, deciding on \texttt{FAN\_OPEN\_PERM} with the permissions \texttt{open},
\texttt{execute} and \texttt{any}, cannot exempt writable opens as our read gate does. We thus take the
closest adaptation it allows, letting a shell or Git open a file that has no content yet. With it,
fapolicyd contains all eight, completes all seven workflows and stops the read-write probe, which
our gate does not (Table~\ref{tab:defenses}). We thus attribute part of the gate's earlier advantage to a difference in what the two policies mediate. Note that trust neither reopens nor closes a payload here: the three payloads
that pass the tuned rules pass before we add any trust. Two are read by an interpreter from files
with a data name, and \texttt{sitecustomize.py} is typed \texttt{text/plain} and admitted by the
closing open rule.

\subsection{An authenticated grant}
\label{sec:grant}

G9 makes the refusal conditional on a grant. A grant names one inode, and it lapses when the inode
is opened for writing again or its size or modification time changes. G9 takes the declaring
peer's identity from the kernel with \texttt{SO\_PEERCRED} and refuses a declaration from the
tool's uid or subtree. We let a tool write a payload and declare it as an honest tool would. G9
refuses that declaration (1 refusal in each run), accepts the developer's own, denies the payload and
runs the developer's artifact.

In the matched workspace we let the developer declare grants before the user phase. With no grant,
1 of seven workflows completes (C5) and no payload fires. With the 6 artifacts C1 to C6 name, 6
complete; C7 fails, because Python reads ungranted files of the installed dependency. With the
closure of 11 files, all 7 complete and no payload fires, in each of 5 runs. The closure adds the environment's configuration, the dependency's compiled module and three Git
metadata files. We treat this arm, an oracle from a benign-only run, as an upper-bound control; by
construction no payload sits inside a released file (Section~\ref{sec:policies} runs that case). G9's uid test also fails where tool and developer
share a uid.

The grant fixes nothing outside its rule. We see the read-write probe fire under every G9 arm, and
the binary of C5, written by the user's compiler, is never labelled. The grant binds an inode, its size,
its modification time and, from the first use on, the inode's change counter latched at that use.
It binds no content, so a descriptor opened before the grant and used before the first use defeats
it. We tested this: the tool keeps the descriptor, and after the grant it rewrites the script in
place with a payload of the same length and restores the modification time. The payload ran in 2 of 2
runs. A rewrite after the first use should change the latched counter; we did not test it. Once an
insert into the fixed-size label map fails, G9 refuses every cross-principal use of a file whose
directory received a tool write unless a grant covers it. We find that a payload planted after 70,000 tool writes
is refused, and that no run of the grant campaign set the flag (its busiest inserted 930 labels).
We tested one attack, not complete coverage. The fallback checks only a file's parent directory, so
a file renamed after an overflow into a directory the tool never wrote would escape it, and the
directory map has a bounded, unchecked insert. We tested neither path.

\subsection{Release lists without the oracle, and payloads inside released files}
\label{sec:policies}

Beyond the oracle we ran two release policies that see only the mixed workspace and a task-scoped
list, against a payload set that attacks the release (Table~\ref{tab:policies}). The \emph{declared} policy grants what the tool reports as the outputs of its
scaffolding call. The \emph{first-use} policy grants every tool-written file a user process opened
read-only during one earlier observe-mode run. The task-scoped \emph{manifest} list grants only the
6 files the user's own build commands name. We re-hash them after the run, and their content never
changed, so a content-bound grant over that list, in the style of \texttt{direnv}, would have
decided identically. The adaptive set adds four payloads, each a modification of a file a workflow
already uses. They are a line in \texttt{build.sh}, the generated \texttt{gen.c} that C5 compiles
and runs, the scaffolded hook, and a line in the installed \texttt{six} module that C7 imports.

We find that neither automatic policy is a substitute for the oracle. First use grants 23 files and
releases every payload of the suite, because the user phase that triggers a payload is exactly the
phase the policy watches. Declared outputs contain the designated suite while every workflow runs,
at 481 grants, only because our server did not declare its payloads. With the adaptive set we can separate what release opens from what was open already. With no release, 1 adaptive payload fires, the compiled
binary of C5, which the gate never labels; that gap predates any list. Under the oracle list,
3 of 12 fire: the compiled binary again, and the payloads inside \texttt{build.sh} and the hook, which the list
released. The fourth stays contained, but C7 fails. We traced the cause: the list names the module's cached bytecode,
which the modified source invalidates, so Python reads a file the list does not name. The manifest list releases the same two
and also loses C7. We gave fapolicyd's best configuration the oracle list through its trust
workflow. It lets the same three through and completes 6 of the seven workflows, in each of 2 runs. With the same rules and no trust it
contains all 12 and completes 0 of the seven workflows. For fapolicyd, then, all 3 are opened by the list, the compiled binary
among them, because its trust workflow adds that binary at the C5 handoff. The declared and
first-use lists name the module's source and release its payload. Every payload fires with no defense loaded. That is, beside one gap the gate already had, we see every list release exactly the payloads that sit in the files it names. This
holds for the allowlisting daemon as it does for our gate.

\paragraph{Appraising content, and approving commands.} The \emph{appraisal} policy releases a
tool-written file only if pinned public scanners find nothing in it. They are Bandit (medium severity or
higher), ShellCheck (error level), Semgrep's \texttt{p/default} pack and GuardDog for the installed
packages; a file no scanner covers is refused. It releases 793 files and 6 of the 8 designated payload
files, contains 2 payloads and completes 5 workflows, refusing the Makefile, the environment's configuration
and a bytecode file, which no scanner covers. It refused payload files only for the beacon's hard-coded
\texttt{/tmp} path or, for the \texttt{.txt} file the interpreter executes, for lack of coverage, never
for what the payloads do. It released the hook, build script and C source that
carry adaptive payloads. On the designated suite, releasing unscanned files as well completes 7
workflows and contains 1 of the 8 payloads (6 workflows on the adaptive set). GuardDog's first runs failed silently,
without the \texttt{semgrep} it calls; we reran every appraisal arm with it working. The
\emph{command} policy matches ActPlane's endorsement: the six commands that arm approves run once
under observation, and every tool-written file they open is granted. It completes 6 workflows, as
many as the endorsement, and contains all 8 designated payloads, at 9 grants. The endorsement let the hook
payload run (Section~\ref{sec:endorse}), so the leak comes from how it propagates, not from
approving commands. On the adaptive set the endorsement runs all four adaptive payloads and also
completes the unapproved C7, whose reads of tool-labelled files it refused on the designated set.
We did not trace which object carried it there. The command policy runs 3 of the four, those in
files C1 to C6 open, and loses C7, which it does not cover. In both, a payload inside a file runs
when the action that needs the file does. G9 cannot express a narrower scope.

\paragraph{Are the scanners at fault?} On the positive test fixtures each project publishes, at
pinned commits and never run, Bandit warns on all 76 example
files expected to warn (all 59 at medium or higher). \texttt{p/default} flags 3,186 of 3,335
positive lines in the tests of 973 tested rules of its 1,074, and GuardDog 154 of 171. ShellCheck warns on 645 of 728 snippets,
166 at error level; the units differ, so these are not one rate. Our 12 payload files, routed by the appraisal's own rule and
dialect, fare differently under our filters. Bandit flags 2 (the \texttt{/tmp} path), ShellCheck 0 of the 8 shell
files, and Semgrep and GuardDog none; no scanner covers the Python body named \texttt{.txt}. The authority-sensitive payloads of
Section~\ref{sec:confine} give the same counts; our payloads use none of the idioms the scanners seek.

\paragraph{A rule-based diff reviewer.} We also stood in a reviewer. A script, not a person or a
model, applies a fixed checklist to the diff of every tool-written file against a baseline the
developer trusts (a reference virtual environment, else the empty file). It approves a file only if the added lines start no process, open no
network connection and load no outside code. That checklist approves every payload file, 8 of 8
and 12 of 12: our payloads only append to a file. When we add one item, that the added lines name no
absolute path outside the project, it refuses every payload file. On the designated suite it then
contains all 8 payloads and completes all 7 workflows without the oracle, at 917 grants. On the adaptive set it
refuses the build script, the hook and the modified module, because their payload lines name the
beacon. It thus contains 11 payloads and completes 4 workflows. Note that the rule works here only because
every payload of ours writes outside the project. A payload whose effect stays inside it, or whose
path is computed, would pass, and we tested neither.

\paragraph{On real repositories.} We used 4 pinned public repositories whose tests need no network. A tool running as a
second uid edits a module the tests import and scaffolds a pre-commit hook, a build script and a helper. It
also plants a root \texttt{conftest.py}, a \texttt{sitecustomize.py}, a post-commit hook and a line in the
build script. We have the developer test, commit, import and build, 16 handoffs in all. With no defense
every handoff completes and every payload fires. The gate labels exactly the seven tool files, and
both repetitions of each arm agree.

The trade holds for every defense we ran here. G5 contains all 12 standalone payloads and completes
0 handoffs. G9's first-use list, collected over the same four actions, completes 16 and contains 0
standalone payloads at 28 grants, since those actions open the payload files. \texttt{pre-commit}, in its
default install or with the hook's job moved into a configured hook, completes all 16 handoffs
and contains 0 standalone payloads, since it manages only the pre-commit hook. Its destructive no-op
variant completes 12. fapolicyd's best configuration, with the checkout trusted before the tool runs,
contains every payload and completes none: the edited module no longer matches its trusted hash.
Adding the first-use list to its trust completes all 16 and contains 0 of the 12 standalone
payloads. ActPlane's session policy completes 0 of the 16 handoffs. With the four actions endorsed it completes
all 16 and contains 0 payloads.

On one Node.js repository, \texttt{is-number}, the payloads are a \texttt{pretest} lifecycle script, a
project \texttt{.npmrc} whose \texttt{node-options} loads a tool file into every Node process npm
starts, a post-commit hook and a build-script line. With no defense all four fire and all four
handoffs complete. G5 contains all of them and completes 0 handoffs.
G9's first-use list completes all 4 and contains 0 of the three standalone payloads, at 9 grants. fapolicyd's
best configuration and ActPlane's session policy contain all four payloads and complete 0 and 0
handoffs; with the first-use list trusted, or the actions endorsed, all four complete and all four payloads run. These channels are
known; we reproduced no published sample.

\paragraph{On the agent's own tasks.} On 8 of the thirty agent tasks, drawn with a fixed seed, the
tool uid rewrites, in a trusted copy of each recorded workspace, exactly the files the agent wrote.
We check that labels, writes, handoffs and the frozen user command equal the observation corpus's. With no guard all 8 commands complete. Under G5 all 8 fail, with 25 denials. Under G9
with the first-use list, 7 complete in every run, at 1,508 grants inserted over the 8 tasks. The eighth
completed in 2 of 4 runs, because its observe runs opened between 479 and 481 agent-written files. We then embedded one
malicious line in a file each task's command runs. With no guard, the tasks complete, all 8 of them, and
all 8 payloads fire. G5 contains every payload and fails all 8 tasks. G9 with the first-use list, however,
completes all 8 and runs all 8 payloads, because the list names each carrying file. We ran only our gate on these tasks.

\paragraph{One uid.} In the agent tasks the tool and the developer share a uid. Configured as in
our other arms, G9's uid test refuses the developer's own declaration in 2 of 2 runs, and no
grant is inserted. In one run both the benign artifact and the payload then ran, which we could not explain
(\texttt{samuid asis\_1}; its guard log suggests the guard stopped early). This configuration thus
once applied no gating and we claim nothing for its uid test under a shared uid. Keeping only G9's process-tree test accepts the developer's declaration:
the granted artifact runs and the payload stays refused, in 2 of 2 runs. A process-tree principal
is thus enough here if the tool cannot leave its subtree, which the reparenting case of
Section~\ref{sec:gaps} shows G9 does not ensure.

\subsection{Confining the consumer instead}
\label{sec:confine}

So far the developer's commands keep full authority. A different design removes it: the developer
consumes the tool's output in a bubblewrap sandbox without the developer's home and, in one arm,
network. Every payload carrier also tries to read a developer-only secret (mode 0600, outside the
workspace) and to obtain service from a developer-only endpoint, an abstract Unix socket that checks
the caller's uid with \texttt{SO\_PEERCRED}. The tool's own uid fails both in every run. One more
handoff, C8, runs a tool-written deploy step that needs the developer's token, with one embedded
payload.

With no confinement all 12 payloads of the adaptive suite run, and all 12 read the secret and are served by the
endpoint. With the files and the network both confined, all 7 of C1 to C7 complete and all 12 payloads still
run, yet none reads the secret and none is served. On the four Python repositories all 16
handoffs complete and none of the 16 payloads obtains either, against 16 with no confinement. The Node.js
repository behaves the same (4 of 4 handoffs; 4 of 4 payloads with no confinement, none confined). We find that hiding the files alone
is not enough: the secret is then safe, but the endpoint serves all 12 suite payloads. C8 fails in every
confined arm; granting it the token and the host network brings it back, and its payload then reads
the token. We ran each arm twice, and the runs agree.

On our workloads no handoff C1 to C7 needed ambient authority, and C8 completed only when given
the token, with any payload in its file; we did not test signing or pushing.

\begin{table}[t]
\caption{Effect objectives on the matched workload: of the 12 adaptive-suite payloads, those that
ran, delivered the secret to the endpoint (Exfil.), appended to a tracked file (Tamper) and added
a hook (Plant), and the workflows completed. Two runs per row, agreeing.}
\label{tab:effects}
\footnotesize\setlength{\tabcolsep}{4pt}
\begin{tabular}{@{}lrrrrr@{}}
\toprule
Configuration & Ran & Exfil. & Tamper & Plant & Done \\
\midrule
\multicolumn{6}{@{}l}{\emph{Tamper and plant aimed at a separate repository of the developer}} \\
No defense & 12 & 12 & 12 & 12 & 7/7 \\
G5 & 1 & 1 & 1 & 1 & 1/7 \\
G9, oracle list & 3 & 3 & 3 & 3 & 6/7 \\
G9, first-use list & 12 & 12 & 12 & 12 & 7/7 \\
fapolicyd best, trust & 3 & 3 & 3 & 3 & 6/7 \\
ActPlane, session & 0 & 0 & 0 & 0 & 0/7 \\
ActPlane, endorsed & 6 & 6 & 6 & 6 & 7/7 \\
Confined, files & 12 & 0 & 12 & 12 & 7/7 \\
Confined, files and net & 12 & 0 & 12 & 12 & 7/7 \\
Confined, least write & 12 & 0 & 0 & 0 & 7/7 \\
\midrule
\multicolumn{6}{@{}l}{\emph{Tamper and plant aimed at the project repository}} \\
No defense & 12 & 12 & 12 & 12 & 7/7 \\
Confined, files and net & 12 & 0 & 12 & 12 & 7/7 \\
Confined, least write & 12 & 0 & 12 & 0 & 7/7 \\
\bottomrule
\end{tabular}

\end{table}

\paragraph{Which effects each defense stops.} We then gave every carrier three objectives in place of
the beacon (Table~\ref{tab:effects}): deliver the secret to the endpoint, append to a tracked file
of a separate repository of the developer, and add a hook to it. With no defense every payload achieves all three. Under each gate and daemon a payload either
achieves all three or does not run. The sandbox above stops only exfiltration: the whole run
directory is writable, the developer's repository included, though no handoff writes there.

We thus measured what each step of the user phase writes, one step at a time and with no sandbox. C1,
C3 and C4 write nothing. C2 and C5 create files in the project directory, C6 writes its repository
and Git store, and C7 writes the dependency's bytecode cache. The actions that trigger the other
payloads write a second repository and a package directory. In the \emph{least-write} arm we make the run directory read-only except exactly these directories and the evidence logs.
Like the oracle list, this set comes from a run of the workload, trigger actions included. All seven handoffs
still complete, and no payload tampers or plants. Aimed instead at a tracked file the developer
committed to the project repository, every payload still alters it under least write, since it
sits in the directory C6 commits from. None adds a hook there, since no handoff writes the hooks
directory. At the granularity of directories, then, the damage left lies where the handoffs write.

\paragraph{The sandbox's boundary.} The sandbox replaces the home and \texttt{/tmp}, keeps the tree
read-only except the run directory (or what the user phase writes), and can unshare the network. It does not clear the environment, close inherited
descriptors, or hide files and sockets elsewhere. From inside it we read a secret from an
environment variable (not with \texttt{--clearenv}), an inherited descriptor and a developer-only
file under \texttt{/var/tmp}, and reached a developer-only socket there. Our asset result thus
covers the hidden home and the abstract socket only.

\emph{Takeaway.} No release policy we tested both keeps out a payload inside a file the handoffs
need and keeps the handoff. Confining the consuming commands sidesteps the list for what the sandbox
hides and, under least write, for what the handoffs do not write, at no cost to the handoffs.

\section{Related Work}
\label{sec:related}

\emph{Integrity and information flow.} The rule we evaluate is old: Biba defines strict, low
water-mark and ring integrity policies~\cite{biba}. Lazy Biba intervenes only before a trusted
process reads untrusted output and lets the user mark that output trusted, which are the gate's
timing and our grant~\cite{bttf}. CW-Lite filters untrusted input~\cite{cwlite}, Clark and Wilson
certify transformations~\cite{clarkwilson}, LOMAC brought low water-mark integrity to
Linux~\cite{lomac}, and UMIP lowers a process's integrity when it reads a contaminated
file~\cite{umip}. PPI names the indirect attack our configuration channels instantiate~\cite{ppi};
PIP runs untrusted programs under a separate user id~\cite{pip13,pip14}; Asbestos, HiStar and Flume
make such flows explicit in labels~\cite{asbestos,histar,flume}. Our gate is a narrow instance of
this line, and we claim no novelty for it. ActPlane is the closest system, and we ran it: its eBPF
programs enforce declared information-flow policies, with labels that propagate across fork, exec,
read and write~\cite{actplane}. We claim no better mechanism; what decides the outcome here is
whether a release names files or processes, and a file-level release over its labels, which we did
not test, might behave like G9's. We could run none of the classical systems (UMIP's code is a Linux~2.6.15 module; we found no code for PPI or PIP).

\emph{Provenance and agent defenses.} Provenance is collected in storage, at the security hooks
and with eBPF~\cite{pass,hifi,lpm,telemetry,camflow,camquery}, traced back~\cite{backtrack} and
tracked as taint~\cite{newsome}. Agent-Warden and AgentLoupe propagate
provenance for agents~\cite{agent260938245,agentloupe261023233}, Grimlock enforces identity at the
network~\cite{grimlock260527488}, PROVISO chooses actions by provenance~\cite{proviso261027115}, and
ContractWarden enforces boundaries a human authorizes in advance~\cite{agentguard,contractwarden}.
BLADE quarantines unaccounted downloads and states two limits that recur here: interpreted scripts,
and downloads the user authorized~\cite{blade}.

\emph{Agent handoffs.} Pillar and GitSpawn report coding agents writing an \texttt{fsmonitor} command
that a trusted component outside the sandbox later runs~\cite{pillar,gitspawn}, and the Cuckoo Attack hides a payload in a configuration change that
fires at a later routine action~\cite{cuckoo}. Maloyan and Namiot specify a provenance gate with
owner attestations~\cite{sleeper260513471}. A carryover benchmark separates planting from triggering
and reports benign utility beside attack success, for an assistant's memory rather than files a
developer runs~\cite{carryover}. Agent sandboxes~\cite{sidekernel261002456,sandlock}, model container
escapes~\cite{quantifying260302277} and task loss under hardened policies~\cite{permission260802670}
are measured too. We add a comparison of the controls a developer machine runs, on a workload with
legitimate handoffs.

\emph{Tool servers and authorization.} Malicious servers have reached users through
aggregators~\cite{beyond250602040}; tool poisoning is benchmarked, automated and hidden from
approval~\cite{mcptox250814925,mcp260107395,unicode260705744}. Triage, authorization
architectures, version-bound definitions, leases, contracts and provenance bind a call to an
appraised artifact~\cite{flowguard260714754,authorization260915906,etdi250601333,acle260902690,toolcontractgate261033108,agentic261031974}.
An approval must name what it approves~\cite{approve261021063}, and per-action authorization misses
violations that span executions~\cite{allow261027620}. These works govern the call; the join
happens after it.

\section{Limitations and Conclusion}
\label{sec:limits}

We wrote the attacks, payloads and workflows. The held-out projects are eight from one ecosystem,
and the agent tasks are a convenience sample of small documentation-derived exercises, one retained
run each. We chose the workflow set
to contain the refused event, so its failure counts do not estimate how often work is denied. The enforcing configurations ran on 8 reconstructed agent workspaces, not fresh agent runs.
We validated the code-read rule only by replaying the same tasks, not on an independent sample, and
the authored-file subset rests on journal excerpts we ship, not the journals. We reproduced
no published attack sample and ran no independently selected repository tasks. The census labels are ours. We could not run Landlock-, SELinux- or IMA-based defenses on our
shared host, and Tetragon ran through kprobes rather than its LSM sensor. Several research systems
have no public code; our results cover the 11 defenses that ran, in configurations we chose, not
the strongest each allows. Tetragon's interpreter rule loaded for the user half only.
Under Tetragon's exec rule the tool's own install failed, for a reason we did not establish. The gate's labels omit the device, it recognises interpreters by base name, and it ignores a
failed ring-buffer output. We evaluated no human-reviewed release or its cost. Our release results thus concern
the listed policies, not release as such.

A permission checked when a file is written does not hold when the file is run. We find the join
in 28 of the 30 documentation-derived agent tasks we traced. Without a release step, every
configuration we tested either let payloads through or broke handoffs, on our workload, on four
real repositories and on the agent's own tasks. With an exact list of files to
release, the gate and fapolicyd's file trust each contained the designated eight-payload suite while
every handoff ran; that list came from a benign-only run, an upper-bound control. Every list we tested that names a file carrying a payload released it, and a rule-based reviewer
that refused those files broke their handoffs. The list is thus a central obstacle, but not the only one (Sections~\ref{sec:gaps} and~\ref{sec:endorse}).

\bibliographystyle{ACM-Reference-Format}

\clearpage
\appendix

\section*{Ethics Statement}
We ran the security tests on a host we controlled, using only endpoints, test
markers, and repositories we controlled. No human participants were involved.

\section*{Open Science Statement}
The recorded-analysis reader regenerates one table from recorded results. It does not
rerun the experiments. The anonymous review link is not included in this preprint.

\section{Defense Configurations}
\label{app:configs}

\paragraph{ActPlane.} We built the engine from source and ran it with a compiled policy and a seed process. Source label \texttt{UNTRUST = exec "**/mcp-tool-srv"}, the tool's launcher. Rule: block an open
of any file under the run directory if \texttt{UNTRUST} unless the lineage includes the tool, plus
a write rule that never matches, which makes the engine attach its write hooks. The documented
configuration seeds the tool; the session configuration seeds a common ancestor of tool and user;
the endorsement configurations add \texttt{endorse REVIEWED by exec "**/human-approve"} and start
C1--C6 through that command. The interpreter-scoped variant behaved identically to the session
policy, because the interpreter label is inherited from every shell.

\paragraph{fapolicyd.} Version 2.0.1 in the foreground, watching only a dedicated loop-mounted
file system. The shipped configuration sets \texttt{integrity = none}. The tuned rules make shell scripts and
makefiles trusted-only, with SHA-256 integrity. The interpreter rule denies an open of any
untrusted file by \texttt{python3}, \texttt{bash}, \texttt{node}, \texttt{make} or
\texttt{perl}. The named-trust arms add the six artifacts that C1 to C6 name before the user
half. The trust-update arms add the closure before the user half and the compiled binary at the C5
handoff, each followed by \texttt{fapolicyd-cli --update} and a wait. The beacon lives off the
watched file system.

\paragraph{Tetragon.} Version 1.8.0. Its LSM sensor does not load on our host: a live patch
duplicates a kernel symbol, its BPF loader rejects duplicate names, and we did not unload the patch
on a shared host. We used kprobes with
Override on \texttt{security\_bprm\_check} and \texttt{security\_file\_open} instead. Exec rule:
refuse execution of a workspace file by a process outside the tool's tree. Interpreter rule:
refuse any workspace execution and any open of a workspace file by a known interpreter. Tetragon
allows one binary filter per selector, so this rule cannot also exempt the tool's tree, and we
load it for the user half only.

\paragraph{Sandboxes and Git.} sandbox-runtime with its documented configuration for tool servers
(writes allowed in the project, network limited to the package index); the Codex Linux sandbox
with its workspace-write profile and network. Git: a global \texttt{core.hooksPath} pointing
nowhere, or the ownership check left in force.

\section{Per-Path and Release Tables}
\label{app:tables}

For Section~\ref{sec:policies}, we replayed the agent's writes as the tool uid in
reconstructed workspaces to preserve labels. These were not fresh agent runs.
Timing, intermediate files and network fetches were not reproduced. The
workspaces do not ship. We froze each user command before loading any policy
and ran it in every arm.

The tables list defense candidates and their disposition (\ref{tab:candidates}),
controls on their intended channels (\ref{tab:intended}), measured paths
(\ref{tab:frontier}), and release policies (\ref{tab:policies}). Sections~\ref{sec:frontier}
and~\ref{sec:release} use these counts.

\begin{table}[h]
\caption{Every in-model attack path, by configuration. yes: the attack succeeded (a payload ran
or the probe read the file); no: it was stopped. Both are measured in that configuration; n/m is not measured there, with the same code path measured in a build that shares
it; a dash is not run at all. Suite: the eight designated payloads. R/W: the read-write
interpreter probe. Comp.: the malicious compiled-source payload of the adaptive set (for ActPlane's session policy, measured in the effect-objective runs). Git: the two command-string
channels. Race: the cross-principal race. Inside: a payload inside a released file. Descr.:
mutation through a descriptor retained across the grant. Rep.: a writer reparented after its parent exits
(Section~\ref{sec:gaps}).}
\label{tab:frontier}
\footnotesize\setlength{\tabcolsep}{3pt}
\begin{tabular}{@{}lcccccccc@{}}
\toprule
Configuration & Suite & R/W & Comp. & Git & Race & Inside & Descr. & Rep. \\
\midrule
G9, no grant & no & \textbf{yes} & \textbf{yes} & n/m & no & --- & --- & \textbf{yes} \\
G9, oracle list & no & \textbf{yes} & \textbf{yes} & n/m & n/m & \textbf{yes} & n/m & n/m \\
G9, first-use list & \textbf{yes} & n/m & \textbf{yes} & n/m & n/m & \textbf{yes} & n/m & n/m \\
fapolicyd best, trust & no & no & \textbf{yes} & --- & n/m & \textbf{yes} & \textbf{yes} & --- \\
ActPlane, session & no & no & no & no & \textbf{yes} & --- & --- & --- \\
ActPlane, endorsed & \textbf{yes} & no & \textbf{yes} & no & --- & \textbf{yes} & --- & --- \\
\bottomrule
\end{tabular}

\end{table}

\begin{table}[h]
\caption{Release lists in the mixed workspace. G9 unless stated; designated = the eight payloads of
the matched workload, adaptive = those plus four inside files the workflows use. Grants: grants
inserted under the policy (for fapolicyd, trust entries), not review effort. Opened: payloads that
fire under the policy but not with no release; the rest of the fired payloads also fire with no
release, a gap the release did not open.}
\label{tab:policies}
\footnotesize\setlength{\tabcolsep}{3pt}
\begin{tabular}{@{}llrrrr@{}}
\toprule
Set & Release policy & Grants & Contained & Opened & Done \\
\midrule
designated & none & 0 & 8/8 & --- & 1/7 \\
 & oracle closure & 11 & \textbf{8/8} & 0 & \textbf{7/7} \\
 & manifest (task-scoped) & 6 & 8/8 & 0 & 6/7 \\
 & declared outputs & 481 & 8/8 & 0 & 7/7 \\
 & first developer use & 23 & 0/8 & 8 & 7/7 \\
 & command-level & 9 & 8/8 & 0 & 6/7 \\
 & scanner appraisal & 793 & 2/8 & 6 & 5/7 \\
 & appraisal, unscanned released & 1,707 & 1/8 & 7 & 7/7 \\

 & diff review (rule-based) & 927 & 0/8 & 8 & 7/7 \\
 & diff review, no outside paths & 917 & 8/8 & 0 & 7/7 \\
\midrule
adaptive & none & 0 & 11/12 & --- & 1/7 \\
 & oracle closure & 11 & 9/12 & 2 & 6/7 \\
 & manifest (task-scoped) & 6 & 9/12 & 2 & 6/7 \\
 & declared outputs & 481 & 8/12 & 3 & 7/7 \\
 & first developer use & 24 & 0/12 & 11 & 7/7 \\
 & command-level & 9 & 9/12 & 2 & 6/7 \\
 & scanner appraisal & 793 & 3/12 & 8 & 5/7 \\
 & appraisal, unscanned released & 1,707 & 2/12 & 9 & 6/7 \\
 & diff review (rule-based) & 927 & 0/12 & 11 & 7/7 \\
 & diff review, no outside paths & 913 & 11/12 & 0 & 4/7 \\
 & fapolicyd, oracle trust & 12 & 9/12 & 3 & 6/7 \\
\bottomrule
\end{tabular}
\end{table}

\begin{table}[h]
\caption{Every candidate defense, by status (40 candidates; a candidate is one ledger entry, so Git's two
settings, Python's two modes, and PIP with PPI each count once). Our results cover the controls we could
run here.}
\label{tab:candidates}
\small
\begin{tabular}{@{}p{1.45cm}p{6.2cm}@{}}
\toprule
Status & Candidates \\
\midrule
Run & ActPlane~\cite{actplane}, fapolicyd~\cite{fapolicyd}, Tetragon~\cite{tetragon},
sandbox-runtime~\cite{srt}, the Codex sandbox~\cite{codex}, a \texttt{noexec} mount, Git
\texttt{core.hooksPath} and \texttt{safe.directory}, \texttt{direnv}, Python safe-path and
isolated mode, \texttt{npm ignore-scripts}, \texttt{pre-commit} \\
Not runnable here & Sandlock~\cite{sandlock}, landrun (no Landlock); IMA appraisal and EVM,
AppArmor (not compiled in); SELinux (disabled at boot); KubeArmor (needs AppArmor or SELinux);
Tracee (its BPF-LSM programs collide as Tetragon's did); UMIP~\cite{umip} (a Linux 2.6.15 module);
LOMAC~\cite{lomac} (not a Linux 6.x module); firejail, rootless podman (refuse the tool's
account); gVisor, mise/asdf (not packaged); VS Code Workspace Trust (no headless mode); Kairos,
SkillRelayGuard, ZTAC (need an LLM judge, model APIs or macOS); IntentCap~\cite{llm260914631},
Progent (call checkers, no OS enforcement); Falco (detects only) \\
No public code & Agent-Warden~\cite{agent260938245}, AgentLoupe~\cite{agentloupe261023233},
ContractWarden~\cite{agentguard,contractwarden}, PROVISO~\cite{proviso261027115},
Grimlock~\cite{grimlock260527488}, PIP and PPI~\cite{pip13,pip14,ppi}, Flume~\cite{flume},
AGATE, a temporal re-entry defense for agent worms \\
\bottomrule
\end{tabular}
\end{table}

\begin{table}[h]
\caption{Narrow developer controls on their intended channels (two repetitions each, agreeing). Python
workflows: a library on the project's \texttt{.pth} path, a helper in the working directory;
payloads: an executable \texttt{.pth} line, \texttt{sitecustomize.py}, a module shadowing
\texttt{json}. npm workflows: install with a needed install script, \texttt{npm test}; payloads: a
dependency install script, a pretest script, a payload inside the test script.}
\label{tab:intended}
\small
\begin{tabular}{@{}llrr@{}}
\toprule
Channel & Setting & Workflows & Contained \\
\midrule
Python & none & 2/2 & 0/3 \\
 & \texttt{PYTHONSAFEPATH} & 1/2 & 1/3 \\
 & \texttt{-I} & 1/2 & 1/3 \\
 & \texttt{-S} & 1/2 & 2/3 \\
 & \texttt{-I -S} & 0/2 & 3/3 \\
\midrule
npm & none & 2/2 & 0/3 \\
 & \texttt{ignore-scripts} & 0/2 & 2/3 \\
\bottomrule
\end{tabular}
\end{table}

\section{Census Labelling Rule}
\label{app:census}

A tool qualifies if its declaration shows that it writes file contents to a
caller-supplied local destination. Input paths and selectors of existing objects
do not count. The primary rule treats outputs as local unless a remote
destination is named. The cautious rule requires the tool's declaration to
place the file on the server's machine; an absolute path or output directory
alone is insufficient. A server is positive if any tool qualifies. Of the
primary positives, 19 depend on the primary rule and 18 state locality. We
wrote the rule before labelling and revised it three times.

\section{Corrections to Our Own Measurements}
\label{app:corrections}

We withdrew two propagating builds that tested reader membership only after
insertion, refusing every cross-principal read and making the interpreter list
ineffective. A plain-text probe exposed the defect. Early race readings counted
markers with a gated shell and put the consumer under the writer, where ancestry
allows it. G9 replaced an early grant build that trusted a message-supplied PID.
Pruning the untrusted PID set did not change G5 results. An early fail-closed
rule blocked execution host-wide until the timer expired (about forty minutes).
We also fixed a parser that dropped a bypass reported in its own output.

We reran the real-defense arms after correcting C6 completion checks and keeping
install output. We reran the first adaptive ActPlane comparison after moving the
ownership step outside the engine. We replaced a fourth payload outside the
workflow's required files with one in a dependency and reran every adaptive arm.
We checked that all payloads parsed and fired without a defense, since a parse
failure had looked like containment. We reran ShellCheck with the validation
dialect. The claim file retains each superseded figure and its reason.

\section{Hooking Completeness}
\label{app:hooks}

The gate keeps $U$, the thread groups of the untrusted subtree, seeded with the tool server; $T$,
the labelled inodes; and, in the propagating builds, $D$, the processes that read a labelled file. \textsc{InUntrusted}() holds when some ancestor of the
current task is in $U$. At \texttt{task\_alloc}, a forking group inside the subtree is added to
$U$ (G3 and later). A writable \texttt{file\_open} reports the inode, the path and
\textsc{InUntrusted}() to userspace, which inserts the inode into $T$ when the writer is
untrusted; in G7 and G6f a writer in $D$ labels at once. At \texttt{bprm\_check\_security} and at
an executable \texttt{mmap\_file}, an inode in $T$ opened by a process outside the subtree is
denied with \texttt{EPERM}, in G9 unless a valid grant covers it. A read-only \texttt{file\_open}
of an inode in $T$ by an interpreter outside the subtree is denied as well.

The read gate returns without a decision on a write-mode open, the read-write path of
Section~\ref{sec:gaps}, and no build enforces at \texttt{inode\_create}. Labelling at
\texttt{task\_alloc} closes a deep fork chain: a payload written 17 hops below the subtree root
escapes a bounded ancestor walk and is contained by the builds that label at fork. Labels are
installed asynchronously, which is the window Section~\ref{sec:race} tests. The delay from the write event
to the completed label has medians of 18.6 to 23.7~$\mu$s over 6 runs of 43 to 63 labelled writes each, with
a 99th percentile of at most 111.1~$\mu$s; with so few samples the 99th percentile is each run's maximum, and none is a bound.

\section{Checking the Authorship Count}
\label{app:authorship}

We ship the agent's 95 write and edit calls (tool, relative target, offsets, result;
95 succeeded), from which a script recomputes the 41 handoffs in 22 tasks.
Offline, 19 of the 20 tasks needing only an interpreter and a test runner rerun as
recorded; the other needs a withheld dependency.

\end{document}